\documentclass[11pt,a4paper]{article}
\usepackage[numbers,sort&compress]{natbib}
\usepackage[T1]{fontenc}
\usepackage{lmodern,amsmath,amssymb,amsthm,array,booktabs,graphicx,microtype}
\usepackage[a4paper,top=28mm,bottom=30mm,left=27mm,right=27mm,footskip=12mm]{geometry}
\usepackage{flafter,placeins,xurl,setspace,xcolor}
\usepackage[font=small,labelfont=bf,labelsep=period]{caption}
\definecolor{ink}{HTML}{182F44}
\definecolor{accent}{HTML}{075D70}
\usepackage[colorlinks=true,linkcolor=accent,citecolor=accent,urlcolor=accent]{hyperref}
\hypersetup{pdftitle={Query exposure and ranking fidelity in policy-controlled vector search},pdfauthor={Sergei Kurilenko},pdfsubject={Information Retrieval}}
\ifdefined\pdfinfoomitdate\pdfinfoomitdate=1\fi
\ifdefined\pdftrailerid\pdftrailerid{}\fi
\newcommand{\tighttable}{\singlespacing\small\setlength{\tabcolsep}{4.0pt}}

\newtheorem{proposition}{Proposition}
\newcommand{\TV}{d_{\mathrm{TV}}}
\newcommand{\norm}[1]{\lVert #1\rVert}
\newcommand{\Normal}{\mathcal N}

\newcommand{\proj}{\operatorname{proj}}
\newcommand{\NumCorpora}{3}

\newcommand{\SeedCount}{5}
\newcommand{\SeedFirst}{20261201}
\newcommand{\SeedLast}{20261205}
\newcommand{\NumCases}{75}
\newcommand{\RankQueries}{574,860}
\newcommand{\PosQueries}{78,462}

\newcommand{\HeldQueries}{478,500}
\newcommand{\TopK}{10}

\newcommand{\RouteTokens}{28.91}
\newcommand{\RouteMin}{89.61}
\newcommand{\RouteMax}{92.42}
\newcommand{\RouteSetMin}{62.34}
\newcommand{\RouteSetMax}{69.00}
\newcommand{\CapPartialPass}{0}
\newcommand{\CapPartialN}{416,484}
\newcommand{\QwenFullBefore}{1,280}
\newcommand{\QwenFullAfter}{529}
\newcommand{\ToyWidth}{25}
\newcommand{\PolarFloat}{3.97\times 10^{-7}}
\newcommand{\PolarDouble}{1.47\times 10^{-14}}
\newcommand{\RagQueries}{40}
\newcommand{\RagAuthorized}{30}
\newcommand{\RagBlocked}{10}

\newcommand{\BlockSupports}{7, 7 and 8}
\newcommand{\BlockAbst}{0}
\newcommand{\RankTol}{1.00\times 10^{-12}}

\newcommand{\SameRequest}{40}
\newcommand{\SameAnswer}{27}
\newcommand{\RoutedSameRequest}{18}
\newcommand{\SameRequestEndpointChanges}{1}
\newcommand{\ExcerptBytes}{640}
\newcommand{\RagTopK}{3}
\newcommand{\RagCalls}{200}
\newcommand{\PrefillCount}{199}
\newcommand{\MarkerN}{20}
\newcommand{\MarkerMatch}{20}
\newcommand{\MarkerRepeat}{20}
\newcommand{\MarkerPositive}{20}
\newcommand{\ModelID}{qwen3:1.7b}
\newcommand{\ModelQuant}{Q4\_K\_M}
\newcommand{\SupplementN}{1,600}
\newcommand{\SupplementPer}{64}

\newcommand{\CkQueries}{80}
\newcommand{\CkStrict}{79}

\newcommand{\CkLevel}{12}
\newcommand{\CkBand}{4096}
\newcommand{\CkLost}{16}
\newcommand{\CkChanged}{12}
\newcommand{\CkRatLost}{0}
\newcommand{\CkIdeal}{27}
\newcommand{\CkDelta}{-2.01}
\newcommand{\CkLow}{-2.75}
\newcommand{\CkHigh}{-1.15}
\newcommand{\CkTarget}{0.25}
\newcommand{\CkGrid}{4,097}
\newcommand{\FitCap}{1,500}
\newcommand{\CkN}{15}
\newcommand{\CkScale}{42}

\newcommand{\AdapterEGap}{4.79}
\newcommand{\PeakMed}{92.20}
\newcommand{\TokenMed}{15.85}
\newcommand{\PeakCases}{75}
\newcommand{\PeakMatches}{16}
\newcommand{\PeakMinDiff}{40.80}
\newcommand{\PeakRandom}{81.90}
\newcommand{\PeakHigher}{61}
\newcommand{\PeakLower}{1}
\newcommand{\PeakEqual}{13}
\newcommand{\IdHigher}{75}

\newcommand{\PairedDelta}{4.60}

\newcommand{\VisitR}{81.81}
\newcommand{\VisitB}{91.00}
\newcommand{\VisitTies}{14}
\newcommand{\VisitChanged}{3}

\newcommand{\VisitRange}{1.07}
\newcommand{\WideTies}{58}
\newcommand{\WideChanged}{11}
\newcommand{\WideIncrease}{9}
\newcommand{\WideDecrease}{2}
\newcommand{\WideRange}{5.11}
\newcommand{\DemoDim}{4}
\newcommand{\DemoDelta}{0.002}
\newcommand{\DemoEta}{0.2}
\newcommand{\DemoLoss}{0.1}
\newcommand{\DemoCosA}{0.6}
\newcommand{\DemoCosB}{0.59}
\newcommand{\DemoGap}{0.01}
\newcommand{\DemoBasis}{0.00395}
\newcommand{\DemoRepeat}{0.00789}
\newcommand{\DemoCeil}{0.00552}
\newcommand{\CapMargin}{10^{-12}}
\newcommand{\StudyBlock}{128}
\newcommand{\StudyTopK}{10}
\newcommand{\StudyBatch}{32}
\newcommand{\CenterSteps}{15}
\newcommand{\SwapPasses}{2}
\newcommand{\OneUnequal}{30}
\newcommand{\ExtraRandom}{3,733}
\newcommand{\ExtraBalanced}{3,427}
\newcommand{\RagProbes}{8}
\newcommand{\RagBlock}{128}

\newcommand{\BoundMedian}{34.36}
\newcommand{\BoundAbove}{75}

\newcommand{\BoundWideFull}{40}
\newcommand{\BoundWideAll}{15}
\newcommand{\PartialCases}{45}
\newcommand{\MixedCases}{30}

\newcommand{\PartialExcessR}{40.14}
\newcommand{\PartialExcessB}{54.08}
\newcommand{\MixedMedian}{97.77}
\newcommand{\PartialHigher}{44}

\newcommand{\MissRandom}{15}
\newcommand{\ShortRandom}{25.49}
\newcommand{\MissBalanced}{15}
\newcommand{\ShortBalanced}{15.17}
\newcommand{\MissBoth}{8}
\newcommand{\SeedLower}{2.5}
\newcommand{\SeedUpper}{97.5}
\newcommand{\SeedDraws}{10,000}
\newcommand{\SeedAll}{3,125}
\newcommand{\SeedMaxMove}{0.0085}
\newcommand{\CkPooled}{-2.03}
\newcommand{\CkGroupSizes}{16, 16, 16, 16, 15}

\makeatletter
\let\ps@pprintTitle\ps@plain
\let\tableinput\@@input
\makeatother
\newcommand{\ToolPython}{3.13.9}
\newcommand{\ToolNumpy}{2.5.3}
\newcommand{\ToolMpl}{3.11.2}
\begin{document}
\pdfbookmark[1]{Query exposure and ranking fidelity in policy-controlled vector search}{title}
\begingroup
\setlength{\parindent}{0pt}
{\color{ink}\fontsize{21}{25}\selectfont\bfseries\raggedright
Query exposure and ranking fidelity in\\policy-controlled vector search\par}
\vspace{11pt}
{\large\bfseries Sergei Kurilenko\par}
\vspace{3pt}
{\small Unaffiliated, Moscow, Russia\quad\href{mailto:sergkurilenko@gmail.com}{\texttt{sergkurilenko@gmail.com}}\par}
\vspace{10pt}
{\color{accent}\hrule height .75pt}
\vspace{11pt}
{\small\noindent\textbf{Abstract.}\enspace Does visiting fewer storage blocks reduce peak directional query load in proportion to total visits? When each query has one authorized policy, we derive a lower bound on the peak from the query directions within policies and the minimum number of blocks visited. We replayed routes on exhaustive scores in \NumCases{} fixed combinations of collection, access policy, encoder and seed. At eight probes the bound exceeded the fraction of visits retained in every case. Median fractions relative to exhaustive search were \TokenMed\% for visits, \BoundMedian\% for the bound and \PeakRandom\% and \PeakMed\% for observed peaks under random placement and balanced clustering, respectively. Both peaks strictly exceeded the bound in all \PartialCases{} cases where every query skipped at least one block. At equal total visits, clustering retained more reference identifiers in every case and left a higher peak in \PeakHigher{}. Workload concentration does not quantify disclosure. For a store observing exact scores and token inner products, we characterize the document geometry determined on the query span. For a separate recipient of noisy scores alone, we derive a necessary condition for independent Gaussian noise to limit distinguishability while preserving the retrieved set.\par}
\vspace{7pt}
{\small\noindent\textbf{Keywords.}\enspace Vector retrieval, Access control, Query leakage, Ranking stability, Retrieval-augmented generation\par}
\endgroup
\section{Introduction}
In a retrieval-augmented generation (RAG) service~\cite{lewis2020retrieval}, a policy server can keep unauthorized documents out of a user's prompt. The storage service can still observe which blocks the system visits together and how each block scores successive queries. Protecting the stored index, restricting the documents returned to the user and limiting what the store learns from this history are separate design decisions.

A router can issue fewer tokens overall and still send nearly parallel queries to the same block. We measure a block's directional load by the largest eigenvalue of the sum of its query outer products. The peak is the maximum over blocks.

Our main experiments share collections and access policies with a companion audit of pairwise policy prediction and top-$k$ stability~\cite{kurilenko2026audit}. The Shard-AC mechanism, the static analysis of rounding and the deterministic top-$k$ gap argument also come from companion studies.

Before placing any documents, we derive a lower bound on the peak from the query directions, block counts and minimum visits per query within each policy. We compare the observed peaks with this bound and with maximum visit counts. Random placement and balanced clustering select equal numbers of query--block pairs at both eight and thirty-two probes. At eight probes the bound ruled out a drop in peak load proportional to the reduction in visits. Clustering retained more reference identifiers in every case at that budget and usually left a higher peak.

For a recipient of noisy scores alone, a block's directional load enters a necessary condition linking distinguishability to changes in top-$k$ membership (Proposition~\ref{prop:tension}). A store with both operands can compute the scores directly. We characterize the geometry it can recover from exact scores and token inner products and give a conditional simulation bound across epochs. We also compare the requests reaching a local generator to check whether retrieval can explain changes in its answers.

\section{Related work}
SHARD~\cite{kurilenko2026shard} studies which documents should share a residual key given a budget on comparable pairs. Our analysis starts with a fixed placement and follows the tokens the store receives as the router directs queries to each block.

Structured encryption specifies what the server may learn through a leakage function~\cite{chase2010structured}. Cernica and Popescu study exact retrieval and measure disclosure under a secret rotation~\cite{cernica2026rotation}. A common rotation preserves the original Gram matrix. In Shard-AC, completing each block makes its ideal row Gram matrix constant at rest. Query tokens introduce additional inner products. We identify the geometry these products determine after repeated visits and measure how perturbing the scores affects the retrieved set.

Filtered-DiskANN searches for approximate nearest neighbors that satisfy a predicate~\cite{gollapudi2023filtered}. Our trusted router also restricts the candidate pool, but the store sees the addresses of the selected blocks. Tiptoe protects the query cryptographically, Compass combines graph traversal with oblivious RAM, and distributed private retrieval can use secret sharing and multiparty computation~\cite{henzinger2023tiptoe,zhu2025compass,zyskind2024private}. Our encrypted comparator operates on a shortlist that a trusted endpoint has already selected. The token counts and local timings we report cover different operations and cannot establish the confidentiality guarantees of those systems.

Namboothiri~\cite{namboothiri2026authorization} formulates authorization-first retrieval for multi-agent RAG in terms of non-interference. We give a condition under which a bound on differences between complete serialized requests carries over to the distribution of answers, and use repeat and positive controls with a local generator.

Our analysis of repeated requests applies standard Gaussian shift calculations, orthogonal invariance and the deterministic top-$k$ gap argument~\cite{dong2022gaussian,mezzadri2007haar} to blocks subject to access policies. Nouyep et al.~\cite{nouyep2026} distinguish policy isolation from representation confidentiality in geometric access control. Kermarrec et al.~\cite{kermarrec2026} compare private vector search systems on a common workload.

In distributed search, uneven demand can overload individual workers. Gottesb\"uren et al.~\cite{gottesburen2025partition} discuss replicating popular shards to relieve busy hosts. Aldebaran~\cite{yadav2026aldebaran} distributes micro-clusters across workers and adapts search effort per query. Our unit of analysis is a logical block in a fixed scoring system. A block need not correspond to a worker, and even blocks with equal visit counts can differ in the directions of the queries they receive.

\section{System and observations}\label{sec:model}
A trusted owner holds normalized document vectors $e_i\in\mathbb S^{d-1}$, text chunks and document identifiers. A trusted policy server checks the grant and issues tokens only for permitted blocks. The honest-but-curious store follows the scoring protocol and retains its observations. A trusted application decrypts the selected chunks, serializes the prompt and invokes the generator locally. Fixed-length AEAD records use a policy key and authenticate the expected handle, row and version as associated data. The trusted application verifies these fields before using the plaintext. The study assumes correct authorization, nonce management and endpoint state. The service can observe traffic volume and timing. Their confidentiality is outside the vector-transcript bound.

For clarity, consider a single policy in an epoch. Each block has $B$ rows including padding. Shard-AC constructs a lifted row matrix $R$ with real rows $(e_i^\top,1)$ and zero padding. For public $\alpha=4B$ choose $A$ with $AA^\top=\alpha I_B-RR^\top$. Write the protected block as $Z=[R\ A]H^\top$ with an independent orthogonal map $H$ in width $w=d+1+B$. A query $q$ receives the token $y=H(q/2,1/2,0_B)^\top$, with the vector understood as concatenation. A real row of $Zy$ equals $(1+\langle e_i,q\rangle)/2$. For the ideal model, $H$ is Haar distributed and independent across blocks and epochs. At rest $ZZ^\top=\alpha I_B$ in exact arithmetic. With ideal Haar maps, all matrices of the same row Gramian lie on the same orthogonal orbit with the same induced law. Code uses finite-precision arithmetic and seeded rotations for measurement.

Within each epoch the transcript records request boundaries and the ordered sequence of block visits per request, up to a single common relabelling of handles. For block $c$, write $Q_c$ for the $d$-by-$m_c$ matrix of its unit queries and $E_c$ for its real document rows. The \emph{Gram transcript} contains addressing, the block score products and the within-block query Gramian. Write $Y_c$ for the matrix of observed tokens and $Z_c$ for the block. On real rows the store obtains $S_c=E_cQ_c$ by doubling each entry of $Z_cY_c$ and subtracting one. It obtains $G_c=Q_c^\top Q_c$ by multiplying each entry of $Y_c^\top Y_c$ by four and subtracting one. With unit queries and unit documents, a real row has lifted score zero only at its antipodal query. For two distinct query vectors sent to this block in one epoch, a row scores zero both times exactly when it is padding. Repeating the same vector need not identify padding. Otherwise our geometric statements condition on known real-row positions. The simulator for the full lifted block includes padding. Separate epochs use separate handle relabellings. The \emph{score-only channel} releases a specified function of scores and withholds the exact operands from its observer. A store that already possesses $Z$ and $y$ can retain $Zy$ whatever the application returns. Any score-only guarantee therefore requires an appropriate trusted or cryptographic boundary. The user's answer text is a third observation. Table~\ref{tab:views} summarizes what the analysis and experiments establish at each boundary.

\begin{table}[htbp]\centering\tighttable
\caption{Observation boundaries and the evidence available for each. The score-only observer is not the Shard-AC store.}\label{tab:views}
\setlength{\tabcolsep}{4pt}
\begin{tabular}{@{}>{\raggedright\arraybackslash}p{.15\linewidth}*{2}{>{\raggedright\arraybackslash}p{.22\linewidth}}>{\raggedright\arraybackslash}p{.34\linewidth}@{}}\toprule
Observer & Observable & Formal result & Evidence and limit \\\midrule
Shard-AC store & Vector blocks, tokens and addresses & Projected geometry and simulation given leakage & Block histories and forward errors. The implementation lacks a certified Haar coupling \\\addlinespace
Score-only recipient & Noisy scores without their operands & Gaussian shift for fixed addresses and cutoff test & Injected noise on fixed pools. Hiding the operands is an assumption \\\addlinespace
RAG user & Answer text & Coupled requests and a common generator law imply an answer TV bound & Natural and synthetic controls. Timing and store views are outside the claim \\
\bottomrule\end{tabular}
\end{table}

\section{How a block's history limits protection}\label{sec:budgets}
\subsection{Exact scores and the observed span}
\begin{proposition}[Geometry from local scores and query inner products]\label{prop:span}
Consider one block with an externally fixed placement, known real-row positions and an externally fixed schedule of visits. The local observations are the exact matrices $S_c$ and $G_c$. Allow all unit document vectors consistent with these data, with no other constraints. Write $U=\operatorname{span}(Q_c)$, $r=\dim U$ and $P=\proj_U$. The inner products of the projected document vectors $Pe_i$ are determined. At $r=d$ every within-block document cosine is determined. For $r<d$, put $u_i=(I-P)e_i$. For a distinct pair $i,j$, both
\[
  \langle Pe_i,Pe_j\rangle-\norm{u_i}\norm{u_j}
  \quad\text{and}\quad
  \langle Pe_i,Pe_j\rangle+\norm{u_i}\norm{u_j}
\]
are compatible with these local observations. A different within-block document Gramian is possible exactly when two or more real rows have nonzero residuals.
\end{proposition}
\begin{proof}
Writing $G_c^+$ for the Moore--Penrose inverse, a compact singular value decomposition gives $Q_c G_c^+Q_c^\top=P$. Hence
\[
  S_cG_c^+S_c^\top=E_cPE_c^\top .
\]
The Gramian fixes the query span as an inner-product space up to isometry. For any real row, its scores prescribe the inner products with a spanning set. They therefore determine its projected vector in that space. Unit length fixes the residual norm. Each nonzero residual can take any direction on the sphere in the orthogonal complement without changing any prescribed inner product. Parallel and antiparallel pairs give the endpoints. In codimension one the choices are signs. In higher codimension intermediate angles give the entire interval. With at most one residual all off-diagonal products are fixed. In the ideal completion the same observed scores and query Gramian also give the same joint block-and-token Gramian, hence the same orbit law.
\end{proof}

The projection formula applies to the observed block even when a router selected it. The converse construction holds the visits fixed. Changing document vectors and recomputing centroids can change the visited addresses, so matching $S_c$ and $G_c$ alone does not ensure an identical routing transcript. Repeated collinear requests need not span the ambient space. Under routing, different blocks can see different query spans. If two full-rank blocks share queries spanning the ambient space, the choice of orthogonal frame must agree on that span. An unrelated block need not share this frame. With overlapping placements, side information or linkage beyond the specified transcript, the single-block ambiguity alone cannot establish a system-wide guarantee.

\subsection{Epochs and finite precision}
Fix a non-adaptive history over the entire epoch horizon. The history and any side information are independent of the fresh ideal keys, handle permutations and dither. Let $L$ contain the public dimensions and block counts, the ordered request incidence pattern up to a common block relabelling in each epoch, and the lifted score and token Gram matrices for each block. The lifted scores include padding rows. Given $L$, a simulator factors the joint Gramian of the block rows and token columns: its block part is $\alpha I_B$, its cross part is the lifted score matrix, and its token part contains the token inner products. It applies independent Haar maps per block and epoch, and one fresh uniform permutation of handles per epoch, common to the block list and the incidence pattern. Orthogonal invariance and independence give the same joint law as the ideal vector transcript. Repeated score or address patterns remain in $L$.

Assume a coupling of the implemented and ideal vector transcripts with identical addresses and public fields. On one event of probability at least $1-p$ over the whole horizon, every published block $b$ has Frobenius error at most $\eta_b$, including unvisited blocks, and every issued token $y$ has Euclidean error at most $\eta_y$. In each law add continuous Gaussian noise, independent across coordinates and independent of the coupled inputs, with scales $\sigma_b,\sigma_y>0$ before the same deterministic serialization. Write $V$ for the serialized implemented transcript and $\mathsf{Sim}_{\sigma}(L)$ for the serialized ideal simulator with that same dither law. Let $\Phi$ denote the standard normal cumulative distribution function. For fixed envelopes,
\begin{equation}\label{eq:epoch}
 \begin{aligned}
 \Delta^2&=\sum_{\rm blocks}\eta_b^2/\sigma_b^2+
          \sum_{\rm tokens}\eta_y^2/\sigma_y^2,\\
 \TV\bigl(\mathcal L(V),\mathcal L(\mathsf{Sim}_{\sigma}(L))\bigr)&\le p+(1-p)g(\Delta),
 \qquad g(x)=2\Phi(x/2)-1 .
 \end{aligned}
\end{equation}
Conditional on the coupled inputs, the dithered views are Gaussian shifts with shared covariance. Their total variation is $g$ of the standardized separation. On the good event $\mathcal E$ it is at most $g(\Delta)$, and elsewhere at most one. Average these conditional bounds and apply the common serialization, which cannot increase TV. For leakage-dependent envelopes use $\mathbb E[\mathbf 1_{\mathcal E}g(\Delta)+\mathbf 1_{\mathcal E^c}]$. Two fixed histories with the same $L$ have a common simulator; a bound on their implemented views follows by summing the two per-history bounds, capped at one. The result does not hide $L$, authenticate outputs or cover adaptive queries to the dithered store. Rekeying does not erase earlier observations. Numerical forward errors against a key's polar reference do not establish a coupling to a Haar key or a horizon-wide failure probability.

\subsection{Noisy scores and set membership}
In the score-only model fix $Q_c$, common addresses and two document matrices $E_0,E_1$ with the same row positions. The recipient observes $E_iQ_c+N$ in world $i$, with independent entries $N_{jt}\sim\Normal(0,\sigma_s^2)$ for $\sigma_s>0$. Let $H_c=Q_cQ_c^\top$ and $D=E_0-E_1$. Then
\begin{equation}\label{eq:score}
 D_{\rm KL}=\frac{\operatorname{tr}(D^\top D H_c)}{2\sigma_s^2},
 \qquad
 \TV=g\!\left(\frac{\norm{DQ_c}_F}{\sigma_s}\right).
\end{equation}
For fixed queries, the log density ratio of world zero to world one has mean under world zero equal to half the squared standardized shift. Projection onto that shift gives the total variation in~\eqref{eq:score}.

\paragraph{Adaptive requests}
For adaptive requests over a finite horizon, use fresh independent Gaussian noise at each answer and augment the transcript with each proposed query and each decision to answer, refuse or stop. Given the same past, the two worlds use the same conditional kernel for proposing a query or stopping. Given that past and the proposed $q_t$, they use the same public decision rule. These steps contribute zero conditional KL divergence. Let $H_{t-1}$ sum $q_jq_j^\top$ over previously answered requests, starting at zero. Answer only if $\lambda_{\max}(H_{t-1}+q_tq_t^\top)\le\Lambda$. Refusals and padding after a stop contribute zero.

Conditional on both the past and $q_t$, an accepted response has Gaussian means separated by $Dq_t$ and common covariance $\sigma_s^2 I$. Write $\mathcal A$ for the answered indices and $H_{\mathcal A}$ for their sum of outer products. The chain rule for the augmented laws $P_0^+,P_1^+$ gives
\[
 D_{\rm KL}(P_0^+\Vert P_1^+)
 =\mathbb E_0\!\sum_{t\in\mathcal A}\frac{\norm{Dq_t}^2}{2\sigma_s^2}
 =\frac{\mathbb E_0\,\mathrm{tr}(D^\top D H_{\mathcal A})}{2\sigma_s^2}
 \le\frac{\Lambda\norm{D}_F^2}{2\sigma_s^2}.
\]
The last inequality holds because $H_{\mathcal A}\preceq\Lambda I$ on each path. Hiding the proposals or decisions cannot increase KL divergence by data processing. Data-dependent private routing could change the address law and is outside this argument.

\paragraph{Set membership for fixed queries}

Let $a_{(j)}$ be the $j$th largest reference score in a fixed authorized pool of size $n>k$, with stable ID ties. Score noise $\sigma_s$, error bounds and cutoff gaps are in inner-product units, not the affine $Zy$ units. The protected measurements convert real-row scores by $s\mapsto 2s-1$ before comparing errors. The block and token dither scales in \eqref{eq:epoch} instead refer to operand coordinates. Define $L$ as the number of reference top-$k$ IDs missing after perturbation, and $G_m=a_{(k-m+1)}-a_{(k+m)}$ for $m\le\min(k,n-k)$. If all score errors are bounded by $u$, then
\begin{equation}\label{eq:gap}
 L\ge m\ \Longrightarrow\ G_m\le 2u.
\end{equation}
Among $m$ missing members at least one reference rank is at most $k-m+1$. Among $m$ entrants at least one rank is at least $k+m$. The entrant must match or exceed the displaced score after perturbation. For a clipped midpoint quantizer with $b$ bits on $[-1,1]$, $u=2^{-b}$ on that interval. Exact cutoff ties cannot be certified by a zero gap.

For independent Gaussian score noise the last included and first excluded item alone give the lower bound below. A union over all included/excluded pairs gives the upper bound. Here $T$ is the reference top-$k$ set and $\bar\Phi=1-\Phi$.
\begin{equation}\label{eq:pairs}
 \bar\Phi\!\left(\frac{G_1}{\sqrt{2}\sigma_s}\right)
 \le \Pr(L\ge1)\le
 \min\!\left(1,\ \sum_{i\in T,\,j\notin T}
 \bar\Phi\!\left(\frac{a_i-a_j}{\sqrt{2}\sigma_s}\right)\right).
\end{equation}
Independent noise across documents makes each difference Gaussian with variance $2\sigma_s^2$. Events for different pairs can be dependent.

\begin{proposition}[Compatibility at a strict cutoff]\label{prop:tension}
Suppose $d\ge2$, $Q_c$ is fixed, and every single-row change of length $\delta\in(0,2]$ must have total variation at most $\eta\in(0,1)$ in the score-only channel. If a query with gap $G_1>0$ must also have $\Pr(L\ge1)\le b_0<1/2$, with $b_0>0$, a necessary condition is
\[
 \frac{\delta\sqrt{\lambda_{\max}(H_c)}}{2\Phi^{-1}((1+\eta)/2)}
 \ \le\ \sigma_s\ \le\
 \frac{G_1}{\sqrt{2}\Phi^{-1}(1-b_0)}.
\]
\end{proposition}
\begin{proof}
A single-row change can have direction along a top eigendirection of $H_c$. Two unit vectors at distance $\delta$ in that direction exist by symmetry about a perpendicular axis. Equation~\eqref{eq:score} then attains the worst-case standardized shift. Invert the increasing $g$ to obtain the first inequality. Invert the boundary-pair lower bound in \eqref{eq:pairs} to obtain the second.
\end{proof}
The lower constraint is uniform over alternative document pairs, whereas the upper constraint is specific to the query and its cutoff. Equivalently, for a nonzero history the ratio $G_1/(\delta\sqrt{\lambda_{\max}(H_c)})$ must be at least $\Phi^{-1}(1-b_0)/(\sqrt{2}\Phi^{-1}((1+\eta)/2))$. An empty interval rules out a common scale. A nonempty interval does not ensure the required stability because other pairs across the cutoff can also exchange places. This test assumes fixed addresses and independent score noise. It gives no protection against a store that sees both operands and can recompute the scores. Perturbing shared block or token coordinates induces a different error law.

\paragraph{Two histories of equal length}
Consider $\DemoDim$ unit queries in dimension $\DemoDim$. One history uses an orthonormal basis, starting with the first coordinate vector. The other repeats that vector throughout. Their largest eigenvalues are $1$ and $\DemoDim$, respectively. For the first query, take two documents with scores $\DemoCosA$ and $\DemoCosB$ and return one. The gap is $\DemoGap$. Require $\delta=\DemoDelta$, $\eta=\DemoEta$ and $b_0=\DemoLoss$. Proposition~\ref{prop:tension} gives a common upper limit of $\DemoCeil$ and lower limits of $\DemoBasis$ and $\DemoRepeat$, respectively, rounded for display. The repeated history fails the necessary test despite having rank one. The basis history passes this test. The ancillary code reconstructs the example.

\section{Trusted routing and representation changes}\label{sec:route}
For a policy containing $n_p$ real rows, allocate $\lceil n_p/B\rceil$ blocks with as many full blocks as possible and one remainder if needed. Partition normalized embeddings by balanced spherical clustering under those exact capacities. The owner retains a unit centroid $\mu_c$ and cap radius $\theta_c=\max_{i\in c}\arccos\langle e_i,\mu_c\rangle$. The server issues tokens to the $\nu$ permitted blocks with the largest centroid scores, capped at the number available. At a one-block budget, if the first block holds at most $k$ real rows and a second block exists, the replay adds the next block so that a cutoff gap can be evaluated. The random-placement control has the same capacities and also routes by centroids. Sorting by stable ID resolves equal document scores.

Writing $C_q$ for the visited blocks of query $q$, we have $\sum_c m_c=\sum_q |C_q|$. With one token per selected block and common token error bounds and noise scales, the token contribution to the squared shift in \eqref{eq:epoch} is proportional to this count. Individual block loads can still be concentrated. The router can sometimes certify that no unvisited row enters the exact top-$k$. For a query at angle $\psi_c$ to $\mu_c$, the largest score in $c$ is bounded by $\cos(\max(0,\psi_c-\theta_c))$ by the spherical triangle inequality. A strictly smaller upper bound for every excluded block than the routed $k$th score certifies full membership. Without this certificate, routed and full sets may still coincide.

\paragraph{A lower bound from policy workloads}
Each block belongs to one policy. Consider a nonempty history of unit queries, each restricted to one policy $p$ with $M_p$ blocks. Each query visits at least $r_p=\min(\nu,M_p)$ distinct blocks of its policy, with at most one visit per block for that query. Write $H_p=\sum_{q\text{ assigned to }p}qq^\top$, counting repeated requests, and $L_p=\lambda_{\max}(H_p)$. Let $H_{c,\nu}$ sum the same outer products over visits to block $c$. The fraction $p_\nu$ of the exhaustive spectral peak retained satisfies
\[
 p_\nu=\frac{\max_c\lambda_{\max}(H_{c,\nu})}{\max_p L_p}
 \ \ge\ \ell_\nu=\frac{\max_p (r_p L_p/M_p)}{\max_p L_p}.
\]
Under exhaustive access every block of policy $p$ has matrix $H_p$. Take a unit leading eigenvector $u$ of $H_p$. In $\sum_{c\in p}u^\top H_{c,\nu}u$ each squared projection $(u^\top q)^2$ occurs at least $r_p$ times. The sum is therefore at least $r_p L_p$. At least one block thus has $\lambda_{\max}(H_{c,\nu})\ge u^\top H_{c,\nu}u\ge r_p L_p/M_p$. Maximizing over policies gives the bound. Equality need not hold.

This bound uses query directions and policy sizes. It is independent of the placement within each policy. The excess over the bound need not be attainable as a saving. Changing the route may also alter retrieval quality.

Let $T,T_C,\widetilde T_C$ denote the full exact set, routed exact set, and perturbed routed set of equal size. Then $|T\setminus\widetilde T_C|\le |T\setminus T_C|+|T_C\setminus\widetilde T_C|$. The first term charges candidate omissions and the second obeys \eqref{eq:gap} on the routed pool. This separates a change of search domain from a change in the scores of the candidates that remain.

The alternative trusted intervention maps each document to $W_d(e-\mu_d)/\norm{W_d(e-\mu_d)}$ and each query through its own $W_q,\mu_q$. It requires nonzero transformed norms. We examine centering and a regularized whitening map, with a query-side Procrustes alignment fitted on training data. For centered document covariance eigenvalues $\lambda_j$, the retained axes have multipliers $(\lambda_j+\tau)^{-\gamma}$ with $\tau>0$. Full and reduced dimension versions change the cosine reference itself. Accordingly, agreement with the original IDs and label-based relevance are measured separately. Any ambiguity induced by $\ker W_d$ concerns a fixed map and embeddings reaching the system only through that map. The trained parameters, addresses and document texts can carry additional information.

\section{Experimental design}\label{sec:design}
The main workload uses \NumCorpora{} retrieval collections. BEIR-4 combines SciFact, NFCorpus, ArguAna and SCIDOCS with collection-specific ID namespaces. FiQA supplies a financial retrieval collection. MedQuAD supplies paired question and answer records with a known linked answer \cite{thakur2021beir,benabacha2019question}. The study uses source and topic assignments on BEIR-4 and MedQuAD, and topic assignments on FiQA. Each document belongs to one policy given by its source or nearest topic cluster. Topic fitting uses $k$-means on normalized projections of TF--IDF vectors by truncated SVD, fitted on a text-hash subset. For each scenario and seed, each query receives one policy drawn uniformly without using relevance labels. Encoders share these grants. A grant can exclude every known positive.

The main curves use all-MiniLM-L6-v2, E5-small-v2 and Qwen3-Embedding-0.6B \cite{minilm2021checkpoint,wang2022e5,zhang2025qwen}. We used \SeedCount{} public benchmark seeds (\SeedFirst--\SeedLast), giving \NumCases{} encoder/scenario/seed cases and \RankQueries{} query evaluations. The same query can contribute under multiple policies, seeds and encoders. Stored embeddings are float32. The exhaustive reference uses float64 products on those stored coordinates. Each compared arm uses the identical authorized pool except where routing explicitly restricts it. BLAS was single-threaded. Equal scores are ordered by stable document ID before truncation.

Top-$k$ ID retention is $1-L/k$. The fraction of queries with $L=0$ measures a different event. Conditional relevance uses Recall@10 for BEIR-4 and FiQA, and linked-answer Hit@10 for MedQuAD, on the \PosQueries{} main-series evaluations having at least one eligible known positive. The pooled relevance difference weights by that eligible count. A missing labeled positive cannot justify assigning zero to an otherwise valid authorized answer. The main results describe these frozen workloads. \par For each interval we drew \SeedDraws{} bootstrap samples of \SeedCount{} whole seed groups with replacement, keeping paired arms together. We report the \SeedLower{}th and \SeedUpper{}th percentiles of the mean of group rates or paired differences, using linear interpolation. A retrospective check over all \SeedAll{} ordered resamples changed the endpoints by at most \SeedMaxMove{} percentage points. This checks Monte Carlo precision only. The intervals describe variation across the observed groups. Repeated queries are not independent replicates.

In a supplemental score-channel check we added GTR-base \cite{ni2022dual} to the same three encoders. After inspecting the main series, we fixed a new protocol before measuring the supplement. For each corpus and seed, \SupplementPer{} eligible evaluation queries were drawn by a deterministic hash order independent of gaps and relevance, without reuse across seeds. The two policies within a corpus shared query IDs. MedQuAD topic-fitting rows were excluded. Each encoder received the same \SupplementN{} scenario/query evaluations, the same grants, and paired noise draws on the same candidate IDs. An unprotected Faiss \texttt{IndexFlatIP} search on float32 vectors provided a numerical control over each complete authorized pool \cite{douze2024faiss}. We obtained all its candidate scores so the same ID tie rule could be applied. Routing and adapter experiments retained their original encoder population.

\paragraph{Routing replay}
We used capacity $B=\StudyBlock$ and cutoff $k=\StudyTopK$. Random placement partitions a random permutation. For balanced placement, we seed spherical clustering with one random document and weight subsequent choices by one minus the best cosine to a current center. After up to \CenterSteps{} nearest-center and normalized-mean updates, the smallest preliminary cluster receives the remainder capacity. In decreasing order of the gap between their two best cosines, documents take their preferred available slots. Up to \SwapPasses{} passes exchange pairs to increase the sum of assigned cosines. Both placements rank blocks by query cosine to the normalized sum of unit rows, using the first member for a near-zero sum and layout order for ties.

For each placement we scored the full authorized pool in batches of up to \StudyBatch{} queries and applied each budget's selection mask to the same float32 protected scores. Routing and spectral calculations used vectors renormalized in float64. We count one logical token per selected query--block pair. Traffic and load describe the selected visits. The replay itself computed all tokens and measured neither network traffic nor routed latency. Batching only the selected operations could change rounding.

\paragraph{Traffic, visit counts and peak spectral load}
For each collection, assignment, encoder and seed we compare balanced clustering and random placement, each with its own exhaustive reference. The two placements use the same block capacities and centroid selection rule. Let $J$ index blocks of that case and $Q_{c,\nu}$ collect the unit queries that visit block $c$ at budget $\nu$. We compare
\[
  t_\nu=\frac{\sum_{c\in J}m_{c,\nu}}{\sum_{c\in J}m_{c,\mathrm{all}}},\qquad
  p_\nu=\frac{\max_{c\in J}\lambda_{\max}(Q_{c,\nu}Q_{c,\nu}^\top)}
                  {\max_{c\in J}\lambda_{\max}(Q_{c,\mathrm{all}}Q_{c,\mathrm{all}}^\top)}.
\]
To measure concentration by count alone we compute $h_\nu=(\max_c m_{c,\nu})/(\max_c m_{c,\mathrm{all}})$, where $m_{c,\nu}$ counts columns of $Q_{c,\nu}$ including repeats. The visit and spectral maxima may occur in different blocks and may move with the budget. All three denominators are positive and match across placements within each case. With $g_p$ queries and $M_p$ blocks for policy $p$, the token count is $\sum_p g_p\min(\nu,M_p)$ plus any one-block expansions. Pooling counts before division weights cases by exhaustive traffic. The ancillary code checks the counts from policy sizes, grant frequencies and recorded expansions.

We compare balanced minus random fractions within each case. Spectral fractions tie within $10^{-10}$ before rounding. For maximum visits and retained IDs we compare integer counts. The placement comparisons, tolerance, visit-count control and policy analysis are retrospective. We recomputed $L_p$ from the frozen unit queries, checked each value by power iteration on the query rows and matched the exhaustive peak in each case. Replaying placement and routing at eight and thirty-two probes reproduced total visits and the recorded quantiles of visit counts and spectral loads. The ancillary code pairs each block's count with its load and provides policy aggregates without identifiers. We calculate $p_\nu-\ell_\nu$ within each case before taking medians.

The numerator of $p_\nu$ summarizes directional load. In the separate score-only model, the largest of the blockwise noise floors in Proposition~\ref{prop:tension} depends on the square root of this numerator for common $\delta$ and $\eta$. That calculation holds the visits fixed. The routed workloads do not measure transcript distinguishability or enforce a noise floor.

\begin{figure}[htbp]
 \centering\includegraphics[width=\linewidth]{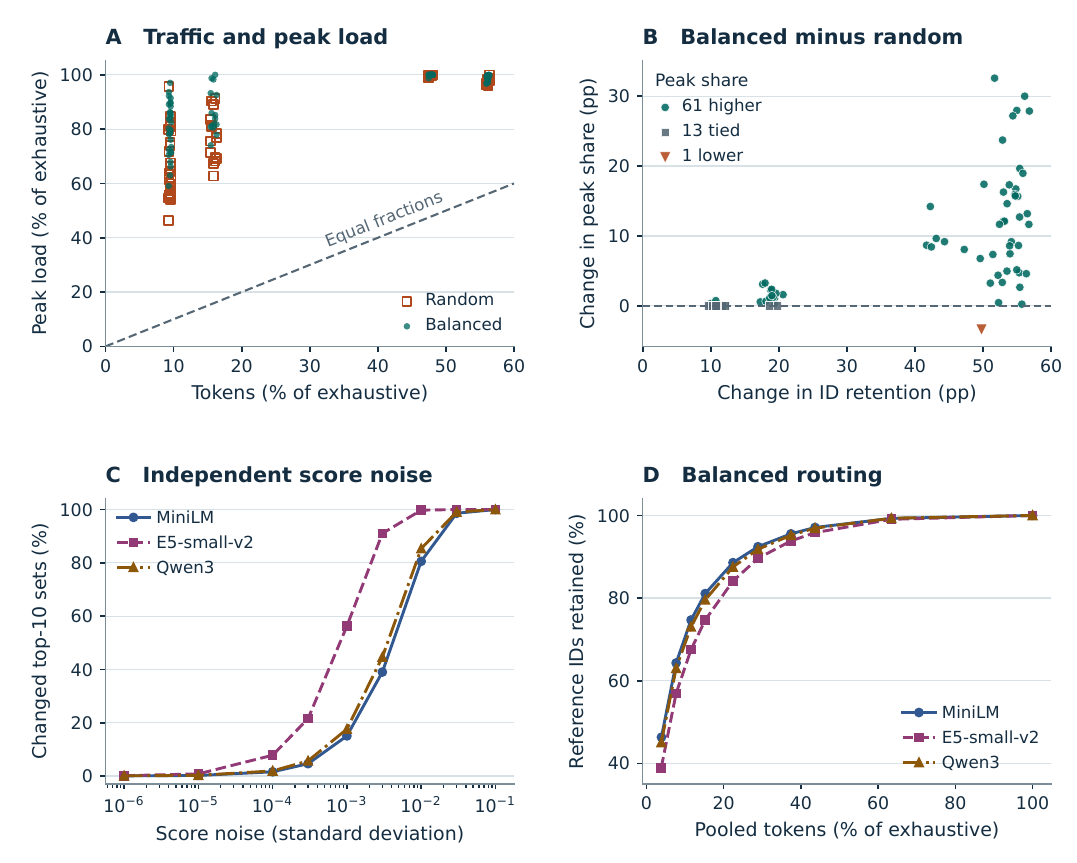}
 \caption{Routing and score perturbations. Traffic counts one logical token per selected query-block pair. At eight probes, panel A plots each case once per placement. The dashed line marks equal fractions. Points can overlap. Panel B gives paired changes in percentage points (pp) at the same budget. A positive horizontal change means more reference IDs retained after protected scoring. Panel C shows the effect of independent score noise on fixed authorized pools. Panel D relates pooled traffic to ID retention under balanced routing. Lines join measured settings.}\label{fig:trade}
\end{figure}

\paragraph{Analysis and visualization}
The numerical summaries and figures use deterministic scripts with Python \ToolPython, NumPy \ToolNumpy{} and Matplotlib \ToolMpl. Figure~\ref{fig:trade} uses paired differences computed from case summaries and pooled series from the same runs. The local answer generator is a separate experimental component described in Section~\ref{sec:rag}.

\paragraph{Use of artificial intelligence.}
OpenAI language models assisted with literature searches, translating and typesetting the manuscript.

\newpage
\section{Retrieval results}\label{sec:results}

\subsection{Independent score noise and finite-precision scoring}
At standard deviation $10^{-3}$, the main and supplemental samples agree on the ordering of the three shared encoders by replacement frequency. E5 is the most sensitive. GTR lies between Qwen3 and E5 on the supplemental sample (Table~\ref{tab:enc}). The Faiss counts use the same authorization, full scan and tie rule. They control for changing the floating-point scoring implementation on this cohort; they do not imply that exact search is insensitive to precision in general. Raw cutoff ties are counted rather than excluded. The matched report does not record a joint breakdown of changes by gap stratum. Section~\ref{app:numeric} compares mean substitution rates with the probability bounds and with deterministic quantization; Table~\ref{tab:scenarios} separates the corpus and policy scenarios.

\begin{table}[htbp]\centering\tighttable
\caption{Top-ten sensitivity at $\sigma_s=10^{-3}$. Changed sets and missing IDs are percentages. The matched supplement reports descriptive 95\% seed-group intervals and raw cutoff tie counts. Faiss counts changes in the noiseless control on the same supplement.}\label{tab:enc}
\begin{tabular}{lrrrrrr}\toprule
 & \multicolumn{1}{c}{Main} & \multicolumn{4}{c}{Matched supplement} & Faiss\\
\cmidrule(lr){2-2}\cmidrule(lr){3-6}
Encoder & Changed & Changed & 95\% interval & Missing IDs & Ties & Count\\\midrule

MiniLM & 15.04 & 14.13 & [13.06, 14.94] & 1.44 & 7 & 0 \\
E5-small-v2 & 56.28 & 56.00 & [53.94, 58.06] & 6.59 & 4 & 0 \\
Qwen3 & 17.62 & 19.00 & [18.00, 20.31] & 1.91 & 0 & 0 \\
GTR-base & -- & 28.25 & [26.12, 30.94] & 2.93 & 6 & 0 \\

\bottomrule\end{tabular}
\end{table}

In the finite-precision Shard-AC experiment, changing the precision of block completion can change the retrieved set even with no added dither. The zero-dither control compares completing in float64 and storing in float32 with a branch that also computes the protection in float32 (Table~\ref{tab:round}). Reversing the order of casting and adding zero dither gives identical block and token values in the two double-computation branches. Block-and-token noise in this experiment is shared across the scores using a given operand, unlike the independent perturbations in Figure~\ref{fig:trade}C.

\subsection{Which documents and blocks survive routing?}
At eight probes the two placements used the same number of logical tokens, \RouteTokens\% of the exhaustive count when pooled across cases. With balanced clustering, protected scoring retained \RouteMin--\RouteMax\% of the reference IDs across encoders (Figure~\ref{fig:trade}D). Even with exact scores, candidate selection preserved the entire reference set on only \RouteSetMin--\RouteSetMax\% of queries. Table~\ref{tab:route} separates the effects of selection and protected scoring at eight and thirty-two probes.

Only the one-probe budget produced unequal token counts. Across repeated evaluations the fallback added \ExtraRandom{} visits under random placement and \ExtraBalanced{} under clustering. The counts differed in \OneUnequal{} of \NumCases{} cases.

\begin{table}[htbp]\centering\tighttable
\caption{Routing relative to exhaustive authorized evaluation. ID retention is measured after protected scoring. For balanced placement, the two set columns count whole-set equality, ignoring order, after candidate selection alone (exact scores) and after protected scoring. $\Delta$Rel is the protected routed change in conditional relevance from full float64 search, on the unit scale.}\label{tab:route}
\begin{tabular}{lrrrrrrr}\toprule
 & & &\multicolumn{2}{c}{IDs retained (\%)}&\multicolumn{2}{c}{Same set (\%)}&\\
\cmidrule(lr){4-5}\cmidrule(lr){6-7}
Encoder & Probes & Tokens (\%) & Random & Balanced & Exact & Protected & $\Delta$Rel\\\midrule

MiniLM & 8 & 28.91 & 69.73 & 92.42 & 69.00 & 68.97 & -0.0643 \\
 & 32 & 63.44 & 93.66 & 99.28 & 95.55 & 95.50 & -0.0014 \\
E5-small-v2 & 8 & 28.91 & 69.22 & 89.61 & 62.34 & 62.30 & -0.0885 \\
 & 32 & 63.44 & 93.26 & 99.06 & 94.17 & 94.09 & -0.0049 \\
Qwen3 & 8 & 28.91 & 70.22 & 91.80 & 66.81 & 66.79 & -0.0468 \\
 & 32 & 63.44 & 93.76 & 99.33 & 95.53 & 95.49 & -0.0012 \\

\bottomrule\end{tabular}
\end{table}

\paragraph{Peak load relative to exhaustive search}
Pooling weights cases by the number of exhaustive visits. The median of the individual traffic fractions was $\TokenMed\%$ at eight probes. The median fraction of the exhaustive peak retained was $\PeakRandom\%$ under random placement and $\PeakMed\%$ under balanced clustering. All \PeakCases{} cases lay above the diagonal for both placements ($p_8>t_8$, Figure~\ref{fig:trade}A). Under clustering the smallest gap was \PeakMinDiff{} percentage points, and \PeakMatches{} cases retained the full peak within tolerance.

\paragraph{Matched traffic across placements}
Switching from random placement to clustering improved ID retention in all \IdHigher{} cases with eight probes (Figure~\ref{fig:trade}B). The peak share rose in \PeakHigher{} cases, tied in \PeakEqual{} and fell in \PeakLower{}, with a median paired increase of \PairedDelta{} percentage points. Ties predominated at thirty-two probes (Table~\ref{tab:peak}).

The paired mean gains in ID retention over random placement at eight probes were MiniLM 22.70 [22.53, 22.94], E5-small-v2 20.39 [20.13, 20.66], Qwen3 21.57 [21.44, 21.67] percentage points (descriptive 95\% intervals). Table~\ref{tab:route-seeds} gives the individual seed-group differences. The size of the gain varied with the corpus and policy (Table~\ref{tab:scenarios}). The random baseline controls for block capacity and the probing rule. It provides no comparison with other filtered search algorithms.

\begin{table}[htbp]\centering\tighttable
\caption{Random (R) and balanced (B) placements. The upper panel gives median shares of exhaustive values (\%) and counts of higher, tied and lower values for B versus R. ID retention uses protected scores. The lower panel gives medians at eight probes. Cases are grouped by whether any queries visited every authorized block. Excess is $p_8-\ell_8$ in percentage points, computed before aggregation.}\label{tab:peak}
\setlength{\tabcolsep}{4.6pt}
\begin{tabular}{@{}lrrrrrrcc@{}}\toprule
 & & Traffic & \multicolumn{2}{c}{Max.\ visits $h_\nu$} & \multicolumn{2}{c}{Peak $p_\nu$} & \multicolumn{2}{c}{B vs.\ R}\\
\cmidrule(lr){4-5}\cmidrule(lr){6-7}\cmidrule(l){8-9}
Encoder & $\nu$ & $t_\nu$ & R & B & R & B & Peak & IDs\\\midrule

MiniLM & 8 & 15.85 & 65.85 & 71.25 & 75.61 & 85.25 & 19 / 6 / 0 & 25 / 0 / 0 \\
 & 32 & 59.25 & 100.00 & 100.00 & 99.72 & 99.98 & 9 / 14 / 2 & 20 / 0 / 5 \\
E5-small-v2 & 8 & 15.85 & 90.24 & 97.50 & 90.32 & 98.29 & 20 / 4 / 1 & 25 / 0 / 0 \\
 & 32 & 59.25 & 100.00 & 100.00 & 100.00 & 100.00 & 8 / 17 / 0 & 21 / 2 / 2 \\
Qwen3 & 8 & 15.85 & 70.00 & 79.27 & 71.41 & 85.19 & 22 / 3 / 0 & 25 / 0 / 0 \\
 & 32 & 59.25 & 100.00 & 100.00 & 100.00 & 100.00 & 8 / 17 / 0 & 22 / 1 / 2 \\
\midrule All & 8 & 15.85 & 81.81 & 91.00 & 81.90 & 92.20 & 61 / 13 / 1 & 75 / 0 / 0 \\
 & 32 & 59.25 & 100.00 & 100.00 & 100.00 & 100.00 & 25 / 48 / 2 & 63 / 3 / 9 \\

\bottomrule\end{tabular}
\medskip\par
\begin{tabular}{@{}lrrrrrrr@{}}\toprule
& & & & \multicolumn{2}{c}{Peak (\%)} & \multicolumn{2}{c}{Excess (pp)}\\
\cmidrule(lr){5-6}\cmidrule(l){7-8}
Queries with full coverage & Cases & $t_8$ (\%) & $\ell_8$ (\%) & R & B & R & B\\\midrule

None & 45 & 9.56 & 26.21 & 69.28 & 82.53 & 40.14 & 54.08\\
Some & 30 & 52.02 & 97.77 & 99.03 & 99.98 & 0.00 & 0.69\\
All cases & 75 & 15.85 & 34.36 & 81.90 & 92.20 & 32.02 & 45.89\\

\bottomrule
\end{tabular}
\end{table}

\paragraph{Concentration imposed by the workload}
The lower bound alone exceeded the traffic fraction in all \BoundAbove{} cases with eight probes ($\ell_8>t_8$). A proportional fall in peak load was therefore impossible at the recorded visit counts. Other workloads need not satisfy $\ell_\nu>t_\nu$.

Every query in the \PartialCases{} BEIR-4 and FiQA cases skipped at least one authorized block. Both placements exceeded the bound in each case. The median excess was \PartialExcessR{} percentage points under random placement and \PartialExcessB{} under clustering. Clustering raised the peak in \PartialHigher{} of these cases.

Some queries visited every block of their policy in the \MixedCases{} MedQuAD cases, where the median bound reached $\MixedMedian\%$ of the exhaustive peak. The coverage groups split exactly along collection boundaries, confounding the effect of coverage with differences between collections.

With thirty-two probes the bound equaled one in \BoundWideFull{} cases, including \BoundWideAll{} in which every query visited all blocks of its policy.

\paragraph{Maximum visits as a control}
With eight probes, $h_8>t_8$ in every case under both placements. The busiest block received a median of $\VisitR\%$ of the exhaustive maximum under random placement and $\VisitB\%$ under clustering.

The two placements agreed on the maximum visit count in \VisitTies{} cases at this budget. In \VisitChanged{} of those cases the spectral peaks differed. Clustering gave the higher peak each time, by up to \VisitRange{} percentage points of the exhaustive peak. The corresponding comparison at thirty-two probes gave different peaks in \WideChanged{} of \WideTies{} cases with equal maxima. The gap reached \WideRange{} percentage points, with clustering higher in \WideIncrease{} cases and lower in \WideDecrease{}. Equal maxima can mask differences in the remaining visit counts. The peak differences could therefore reflect changes in both visit patterns and query directions.

For each eight-probe run we also checked the highest spectral load among all blocks tied for the most visits. It fell short of the peak in \MissRandom{} of \NumCases{} cases under random placement and \MissBalanced{} of \NumCases{} under clustering. The two groups shared only \MissBoth{} cases. The largest shortfalls were \ShortRandom{} and \ShortBalanced{} percentage points of the exhaustive peak, respectively.

\paragraph{Numerical rank and the spherical test}
For Qwen3, exhaustive access yielded \QwenFullBefore{} block instances at full numerical rank, versus \QwenFullAfter{} at eight probes. We count eigenvalues of $H_c$ exceeding \mbox{$(\RankTol)\max(d,m_c)\lambda_{\max}(H_c)$}. This numerical rank can differ from the algebraic rank in Proposition~\ref{prop:span}. A zero matrix has rank zero. Table~\ref{tab:expose} reports the block medians and rank counts. Neither rank nor spectral load describes the entire address history.

Across the main encoders, the spherical test certified the full reference set in \CapPartialPass{} of the \CapPartialN{} eight-probe evaluations that excluded at least one block. Table~\ref{tab:cap} reports full coverage separately. For stored vectors, we multiply the angular bound by the query norm and by the largest row norm in the block if the bound is nonnegative, or the smallest row norm if it is negative. We then add $\CapMargin$. Checking all reference scores in the recorded run revealed no false passes. This retrospective check gives no rounding-error certificate for future inputs or guarantee for protected scoring.

\subsection{Changing the representation before protection}
Across \HeldQueries{} held-out evaluations, we compared each representation with the unadapted reference and measured its sensitivity to noise relative to its own clean scores. We summarized each case by its median cutoff gap. For E5, full regularized whitening with query alignment increased the median across these cases by a factor of \AdapterEGap{} (Table~\ref{tab:ad}). Without noise, the adapted top-$k$ sets retained an average of 57.82\% of the original IDs. Using the adapter's own clean sets as the reference, we found that noise at $\sigma_s=10^{-2}$ changed at least one ID for 81.87\% of queries.

Centering alone produced nearly the same median gap for E5 as the full adapter. Whitening without alignment gave similar conditional relevance under noise. These controls leave open how much of the gain came from Procrustes alignment. Table~\ref{tab:scenarios} breaks down the relevance comparison under noise by corpus and policy.

\begin{table}[htbp]\centering\tighttable
\caption{Held-out adapter comparisons. Gap is the median of case medians at the clean cutoff. Clean IDs compares the clean set with the unadapted reference. Changed measures membership turnover under $\sigma_s=10^{-2}$ relative to each representation's own clean set. The last three columns report conditional relevance. Full and Reduced include query alignment.}\label{tab:ad}
\setlength{\tabcolsep}{4pt}
\begin{tabular}{llrrrrrrr}\toprule
Encoder & Adapter & Dim. & Gap & Clean IDs (\%) & Changed (\%) & Clean & Noise & 6-bit\\\midrule

MiniLM & Raw & 384 & $2.62\times 10^{-3}$ & 100.00 & 80.50 & 0.755 & 0.754 & 0.758 \\
 & Full & 384 & $2.97\times 10^{-3}$ & 64.72 & 76.01 & 0.756 & 0.754 & 0.757 \\
 & Reduced & 256 & $3.05\times 10^{-3}$ & 64.52 & 75.19 & 0.755 & 0.754 & 0.756 \\
E5-small-v2 & Raw & 384 & $4.87\times 10^{-4}$ & 100.00 & 99.78 & 0.741 & 0.702 & 0.716 \\
 & Center only & 384 & $2.33\times 10^{-3}$ & 59.48 & 81.55 & 0.735 & 0.732 & 0.740 \\
 & Whiten only & 384 & $2.25\times 10^{-3}$ & 55.02 & 83.07 & 0.743 & 0.740 & 0.748 \\
 & Full & 384 & $2.33\times 10^{-3}$ & 57.82 & 81.87 & 0.742 & 0.739 & 0.747 \\
 & Reduced & 256 & $2.30\times 10^{-3}$ & 56.48 & 79.52 & 0.735 & 0.732 & 0.740 \\
Qwen3 & Raw & 1024 & $2.13\times 10^{-3}$ & 100.00 & 85.64 & 0.803 & 0.802 & 0.805 \\
 & Full & 1024 & $2.65\times 10^{-3}$ & 69.01 & 78.60 & 0.805 & 0.802 & 0.805 \\
 & Reduced & 512 & $2.82\times 10^{-3}$ & 69.14 & 77.27 & 0.804 & 0.802 & 0.804 \\

\bottomrule\end{tabular}
\end{table}

\FloatBarrier
\section{From authorized chunks to model answers}\label{sec:rag}
\begin{proposition}[Answer non-interference]\label{prop:prompt}
Fix a question, a grant and the public model state. Compare two corpora agreeing on all authorized identifiers, memberships, embeddings and texts. Suppose placement, routing, scoring, tie resolution, decryption and request assembly use only this slice, common public state and random coins with the same joint conditional law. Suppose the generator has the same conditional output law given the serialized request in both worlds. If the two request procedures can be coupled to differ with probability at most $\delta_P$, then the total variation between answer-text distributions is at most $\delta_P$. In particular the laws coincide for equal requests under the coupling.
\end{proposition}
\begin{proof}
Use the given coupling for request assembly. On equal serialized requests use a common draw from the shared generator kernel. The answers can differ only on the remaining event. The coupling bound gives the result.
\end{proof}
Policy-local placement and fixed model and adapter parameters matter here. Retraining a global adapter on changed hidden records can alter an authorized request. A dishonest store may withhold or reorder genuine records as a function of hidden state even if every returned ciphertext authenticates. Proposition~\ref{prop:prompt} covers an honest store and the answer-text observation.

We used \texttt{\ModelID} (\texttt{\ModelQuant}) with MiniLM retrieval, a fixed prompt template and up to \RagTopK{} numbered passages. Documents were indexed with their original full-document embeddings, but each passage supplied only the first \ExcerptBytes{} UTF-8 bytes, shortened to the last complete character. In this separate timing experiment the routed arm generated tokens only for the selected blocks (up to \RagProbes{}, capacity \RagBlock{}). Local retrieval time includes centroid selection in that arm, protected scoring, authenticated decryption and decoding. Each observation used a fresh call, with temperature zero and the same per-question seed across arms. The natural cohort comprises MedQuAD frequency questions; the endpoint requires a complete paired reference sentence supported by a valid citation into the actual prompt. It measures extractive agreement, not clinical correctness.

\begin{table}[htbp]\centering\tighttable
\caption{Local generator results. Hits and grounded answers use questions with an authorized reference. Intervals are descriptive seed-group intervals for grounded answers. Retrieval and model round-trip times are median / p95 in milliseconds across all natural questions, measured separately.}\label{tab:rag}
\begin{tabular}{lrrrrr}\toprule
Retrieval & Hit@\RagTopK{} & Grounded & 95\% interval & Retrieval ms & Model ms\\\midrule

Authorized plaintext & 27/30 & 22/30 & [0.60, 0.90] & 5.87 / 10.13 & 525.0 / 692.2 \\
Protected exhaustive & 27/30 & 21/30 & [0.53, 0.87] & 5.37 / 11.15 & 500.9 / 754.9 \\
Protected routed & 26/30 & 19/30 & [0.37, 0.87] & 1.50 / 2.63 & 476.9 / 675.2 \\

\bottomrule\end{tabular}
\end{table}

There were \RagAuthorized{} questions with an authorized reference and \RagBlocked{} with a blocked reference. For the latter, an answer supported by some authorized passage was observed on \BlockSupports{} questions under open, protected exhaustive and routed search respectively. Across those arms there were \BlockAbst{} explicit abstentions. Other authorized documents can supply relevant evidence when the paired reference is blocked. The protected exhaustive and plaintext paths assembled identical requests on \SameRequest/\RagQueries{} natural questions; \SameAnswer{} pairs had byte-identical raw responses. Formatting alone can also change a byte comparison. Among matching requests with an authorized reference, the primary endpoint differed on \SameRequestEndpointChanges{} pair, so the exhaustive-versus-plaintext difference cannot be attributed to retrieval. Routed and plaintext requests matched on \RoutedSameRequest/\RagQueries{} questions. The routed-minus-plaintext difference in grounded-answer rate was -0.100 (95\% interval [-0.23, 0.00]). The interval is descriptive, not an equivalence test; the result does not isolate the effect of retrieval from generator variation. Table~\ref{tab:rag} shows a reduction in retrieval time, not a comparable end-to-end speedup. Model time is measured separately and can depend on context, output length and caching.

In a separate synthetic catalog, changing only a hidden record preserved both the serialized request and the raw answer on \MarkerMatch/\MarkerN{} item pairs. An unchanged-world repeat matched on \MarkerRepeat/\MarkerN{}. Changing the authorized code changed the request and produced the correct corresponding codes in both worlds for \MarkerPositive/\MarkerN{} pairs. These controls show that the generator responded to the authorized evidence in this fixture. Distributional equality for arbitrary corpora still depends on Proposition~\ref{prop:prompt}. The run retained \RagCalls{} responses. Server-side prefill duration was available for \PrefillCount{} of them. The client measured round-trip time independently.

\FloatBarrier
\section{Discussion and conclusions}
For the visit counts observed at eight probes, the policy workloads ruled out a proportional drop in peak load. Even when every query skipped blocks, the peak could lie well above the bound. At equal traffic, clustering retained more reference IDs in every case and raised the peak in \PeakHigher{} of \NumCases{} cases.

The maximum visit count captured much of the imbalance. Since two placements can tie on that count yet differ in peak load, we recommend tracking both alongside ID retention and exact set matches. The workloads used constructed policies, incomplete relevance judgments and few seed groups.

For a recipient of noisy scores alone, a higher peak raises the worst-case noise floor at fixed addresses, while small cutoff gaps limit tolerable noise. The store can compute exact scores from both operands in the ideal model. Together with token inner products, those scores determine document geometry on the query span. The simulation bound depends on the stated leakage and a coupling we have not established for the implementation. The encrypted comparison in Section~\ref{app:ck} starts with a trusted shortlist and leaves candidate generation unprotected.

The generator experiment covered one encoder, one local model and one question family. Plaintext and protected exhaustive retrieval produced identical requests for all \RagQueries{} natural questions. The grounding outcome changed for \SameRequestEndpointChanges{} pair with an authorized reference. The identical requests rule out retrieval as the cause of that change.

\FloatBarrier
\singlespacing
\section*{Data and code availability}
The \texttt{anc/} directory in the arXiv source archive contains the numerical summaries, case counts and code used to reconstruct the tables and figure. The original collections are available from \href{https://github.com/beir-cellar/beir}{BEIR} and \href{https://github.com/abachaa/MedQuAD}{MedQuAD} under their respective terms. The ancillary package excludes individual questions and answers, document and query identifiers, embeddings and model weights. The reported timings and generation results are observations from the original runs.

\section*{Author contributions}
Sergei Kurilenko designed the study, developed the methods and software, curated the data, performed the analysis and validation, prepared the figures, and wrote and revised the manuscript. The author is responsible for the scientific decisions, review of the results and the final content.

\section*{Funding}
The author received no funding for this work.

\section*{Declaration of competing interest}
The author has no competing financial interests or personal relationships that could have influenced this work.

\section*{Ethics and consent}
The study used existing collections and synthetic controls. It recruited no participants and collected no new participant data. Ethics approval and consent were not required.

\FloatBarrier
\singlespacing

\FloatBarrier
\par\medskip
\setcounter{table}{0}
\setcounter{section}{0}
\renewcommand{\thetable}{S\arabic{table}}
\renewcommand{\thesection}{S\arabic{section}}
\renewcommand{\theHtable}{supp.\arabic{table}}
\renewcommand{\theHsection}{supp.\arabic{section}}
\section{Numerical checks and retrieval diagnostics}\label{app:numeric}
All comparisons use the candidate pool and stable identifier tie rule of the main article. Table~\ref{tab:bounds} compares independent-noise observations with the pairwise bounds in the article. To compute the upper bound, we sum the contributions from nearby competitors explicitly. For the tail, we multiply an upper bound on the largest remaining term by the number of terms left. The last column uses the maximum error over the entire authorized pool. Each entry averages a per-query probability bound or a realized event on the same workload. The bounds apply to the probability of a change for each query. With one noise draw per query, the observed rate can fall outside the band formed by averaging the bounds.

\begin{table}[!htbp]\centering\small
\caption{Gaussian perturbation in the main series. Lower and pairwise upper bound the probability of any membership change. Missing is the mean percentage of top-ten IDs replaced. All outcome columns are percentages.}\label{tab:bounds}
\begin{tabular}{lrrrrrr}\toprule
Encoder & $\sigma_s$ & Lower & Changed & Pairwise upper & Missing & Max-error upper\\\midrule

MiniLM & 0.0001 & 1.56 & 1.57 & 1.65 & 0.16 & 17.98 \\
 & 0.001 & 12.39 & 15.04 & 19.30 & 1.52 & 83.31 \\
 & 0.01 & 39.61 & 80.57 & 96.58 & 12.49 & 99.98 \\
E5-small-v2 & 0.0001 & 7.00 & 7.81 & 8.92 & 0.78 & 61.28 \\
 & 0.001 & 32.18 & 56.28 & 80.61 & 6.64 & 99.73 \\
 & 0.01 & 47.72 & 99.77 & 99.98 & 48.79 & 100.00 \\
Qwen3 & 0.0001 & 1.88 & 1.92 & 2.00 & 0.19 & 21.28 \\
 & 0.001 & 14.24 & 17.62 & 23.46 & 1.79 & 87.58 \\
 & 0.01 & 41.06 & 85.34 & 97.83 & 14.55 & 99.98 \\

\bottomrule\end{tabular}
\end{table}

In the finite-precision control, B1 computes protected values in float64 and casts before adding dither, B2 adds dither before casting, and B3 computes the protection in float32. All three use the store's float32 scoring routine. Table~\ref{tab:round} shows the zero-dither comparison. A query is uncertified when the strict sufficient gap condition fails, which can occur with an unchanged result. In a separate synthetic calibration at width \ToyWidth{}, median block forward errors against the high-precision polar reference were $\PolarFloat$ under float32 and $\PolarDouble$ under float64. Neither median estimates the probability that the error bounds fail over the full horizon.

\begin{table}[!htbp]\centering\small
\caption{The left table reports zero-dither scoring over \RankQueries{} evaluations. The right table gives the percentage of queries changing the top-ten set after deterministic midpoint quantization of float64 reference scores.}\label{tab:round}
\begin{tabular}{lrrr}\toprule
 & Changed & Missing IDs & Uncertified\\\midrule
B1 & 322 & 322 & 1,958 \\
B2 & 322 & 322 & 1,958 \\
B3 & 378 & 378 & 2,216 \\

\bottomrule\end{tabular}
\hspace{1em}
\begin{tabular}{lrrr}\toprule
Encoder & 6-bit & 8-bit & 12-bit\\\midrule
MiniLM & 81.58 & 41.35 & 3.36 \\
E5-small-v2 & 97.09 & 86.06 & 15.54 \\
Qwen3 & 85.38 & 46.66 & 4.09 \\

\bottomrule\end{tabular}
\end{table}

\begin{table}[!htbp]\centering\small
\caption{Block histories under balanced routing. Rank and $\lambda_{\max}$ are medians of within-case block medians. Full rank counts block instances at full numerical rank.}\label{tab:expose}
\begin{tabular}{llrrr}\toprule
Encoder & Probes & Rank & $\lambda_{\max}(H_c)$ & Full rank\\\midrule

MiniLM & all & 381 & 54.1 & 0 \\
 & 8 & 52 & 7.1 & 0 \\
 & 32 & 231 & 22.6 & 0 \\
E5-small-v2 & all & 383 & 599.9 & 0 \\
 & 8 & 22 & 18.5 & 0 \\
 & 32 & 174 & 136.3 & 0 \\
Qwen3 & all & 775 & 114.3 & 1,280 \\
 & 8 & 40 & 9.3 & 529 \\
 & 32 & 223 & 37.7 & 1,190 \\

\bottomrule\end{tabular}
\end{table}

\begin{table}[!htbp]\centering\small
\caption{Full coverage and nontrivial spherical-cap passes. Full coverage is counted over all evaluations and passes trivially. Partial-pool passes are counted only over evaluations with at least one excluded block, against the float64 reference.}\label{tab:cap}
\begin{tabular}{lrrr}\toprule
Encoder & Probes & Full coverage / all & Passed / partial pools\\\midrule

MiniLM & 8 & 52,792/191,620 & 0/138,828 \\
 & 32 & 149,329/191,620 & 0/42,291 \\
E5-small-v2 & 8 & 52,792/191,620 & 0/138,828 \\
 & 32 & 149,329/191,620 & 0/42,291 \\
Qwen3 & 8 & 52,792/191,620 & 0/138,828 \\
 & 32 & 149,329/191,620 & 0/42,291 \\

\bottomrule\end{tabular}
\end{table}

\begin{table}[!htbp]\centering\small
\caption{Paired balanced-minus-random gains in protected ID retention at eight probes, in percentage points, pooled over scenarios within each seed group.}\label{tab:route-seeds}
\begin{tabular}{lrrr}\toprule
Seed & MiniLM & E5-small-v2 & Qwen3\\\midrule

20261201 & +22.64 & +20.12 & +21.32 \\
20261202 & +23.17 & +20.65 & +21.67 \\
20261203 & +22.64 & +20.32 & +21.61 \\
20261204 & +22.49 & +20.83 & +21.57 \\
20261205 & +22.55 & +20.03 & +21.69 \\

\bottomrule\end{tabular}
\end{table}

\begin{table}[!htbp]\centering\small
\caption{Descriptive comparisons by corpus and policy. $N$ is the number of main score-noise and routing evaluations; Changed is whole-set turnover at $\sigma_s=10^{-3}$ (percent). At eight probes, $N_+$ is the number with an eligible known positive; $\Delta$Rel is protected balanced versus exhaustive float64 relevance; ID gain is protected balanced minus protected random ID retention (percentage points). The adapter columns use the held-out eligible-positive count and Full minus Raw relevance at $\sigma_s=10^{-2}$. Relevance is Recall@10 for BEIR-4 and FiQA, linked-answer Hit@10 for MedQuAD.}\label{tab:scenarios}
\setlength{\tabcolsep}{3.5pt}
\begin{tabular}{@{}llrrrrrrr@{}}\toprule
 & & \multicolumn{2}{c}{Score noise} & \multicolumn{3}{c}{Routing} & \multicolumn{2}{c}{Adapter}\\
\cmidrule(lr){3-4}\cmidrule(lr){5-7}\cmidrule(lr){8-9}
Encoder & Scenario & $N$ & Changed & $N_+$ & $\Delta$Rel & ID gain & $N_+$ & $\Delta$Rel\\\midrule

MiniLM & BEIR-4 / source & 15,145 & 15.17 & 3,790 & -0.0249 & +55.97 & 3,790 & -0.0150 \\
 & BEIR-4 / topic & 15,145 & 15.70 & 4,309 & -0.0190 & +53.99 & 4,309 & -0.0181 \\
 & FiQA / topic & 3,240 & 13.02 & 522 & -0.0516 & +55.38 & 522 & -0.0130 \\
 & MedQuAD / source & 79,045 & 14.12 & 8,702 & -0.0927 & +11.94 & 7,021 & +0.0122 \\
 & MedQuAD / topic & 79,045 & 15.91 & 8,831 & -0.0761 & +19.75 & 7,037 & +0.0078 \\
E5-small-v2 & BEIR-4 / source & 15,145 & 58.78 & 3,790 & -0.0629 & +49.78 & 3,790 & +0.0763 \\
 & BEIR-4 / topic & 15,145 & 56.98 & 4,309 & -0.0592 & +52.09 & 4,309 & +0.0561 \\
 & FiQA / topic & 3,240 & 61.20 & 522 & -0.0859 & +42.76 & 522 & +0.0797 \\
 & MedQuAD / source & 79,045 & 52.95 & 8,702 & -0.1459 & +10.10 & 7,021 & +0.0189 \\
 & MedQuAD / topic & 79,045 & 58.80 & 8,831 & -0.0572 & +18.06 & 7,037 & +0.0182 \\
Qwen3 & BEIR-4 / source & 15,145 & 19.93 & 3,790 & -0.0224 & +53.80 & 3,790 & +0.0002 \\
 & BEIR-4 / topic & 15,145 & 20.82 & 4,309 & -0.0188 & +53.33 & 4,309 & -0.0068 \\
 & FiQA / topic & 3,240 & 15.06 & 522 & -0.0288 & +55.64 & 522 & -0.0204 \\
 & MedQuAD / source & 79,045 & 16.45 & 8,702 & -0.0695 & +10.72 & 7,021 & +0.0028 \\
 & MedQuAD / topic & 79,045 & 17.83 & 8,831 & -0.0495 & +18.77 & 7,037 & +0.0024 \\

\bottomrule\end{tabular}
\end{table}

\newpage
\section{Exploratory comparison on encrypted shortlisted scores}\label{app:ck}
We tested approximate sign comparisons on CKKS ciphertexts \cite{cheon2017ckks,lee2020comparison,mazzone2025ranking}. The trusted endpoint computed the float64 scores, selected the sixteen highest-scoring authorized items, reordered them by ID and encrypted score pairs. The evaluator computed normalized differences $x=(a-b)/2$, applied an odd comparator and summed the comparisons per item. The endpoint decrypted the sums and selected ten IDs. This does not protect candidate generation or establish rank-only confidentiality for the decrypted real-valued sums. Even unmodified pairwise differences preserve order when summed in exact arithmetic, while revealing more than ranks.

The reference composes cubic minimax stages on $\delta\le |x|\le1$. The alternatives use offline d-Lawson fits of types $(1,2)$ and $(3,2)$ with enforced parity and positive denominators \cite{zhang2023lawson}. Of \CkQueries{} queries, \CkStrict{} had a strict cutoff. At $\delta=1/\CkBand$ and \CkLevel{} levels the cubic lost \CkLost{} IDs across \CkChanged{} strict-cutoff queries versus \CkRatLost{} for either rational circuit. For each seed $s$ we divided missing IDs by $k n_s$, where $k=\TopK$ and $n_s$ counts queries with a strict cutoff (\CkGroupSizes{} in seed order). We subtracted the cubic rate from each rational rate within each seed. Both contrasts averaged \CkDelta{} percentage points with equal weight per seed (descriptive 95\% seed interval \CkLow{} to \CkHigh{}). Pooling the strict queries instead gave \CkPooled{} percentage points. The cubic also retained all strict sets at lower tested budgets at this margin. Neither rational circuit attained the common sign-error target at fewer tested levels. The result is confined to one comparison cell, not evidence of a depth advantage.
For $q(x)=q_0+q_2x^2$ let $m,M$ denote its positive minimum and maximum on $[-1,1]$. Set $c=2/(m+M)$, $v_0=cp$ and $e_0=1-cq$. An inverse stage computes $v_{j+1}=v_j(1+e_j)$ and $e_{j+1}=e_j^2$. Induction gives $v_h=(p/q)(1-e_0^{2^h})$ in real arithmetic. The experiment used $D-2$ such stages at level budget $D$ and $D/2$ cubic stages in the polynomial arm. It verified each output ciphertext's level directly using Lattigo v6.1.1, ring degree $2^{\CkN}$ and default scale $2^{\CkScale}$. Each seed had fresh keys and shared encrypted inputs across arms.

\begin{table}[!htbp]\centering\small
\caption{Encrypted score comparison. The maximum absolute sign error is taken over the appropriate band of a common \CkGrid-point mesh and all keys. Counts are individual reference IDs lost over strict-cutoff queries. P denotes the cubic composition, R1 and R3 the rational types $(1,2)$ and $(3,2)$.}\label{tab:ckks}
\begin{tabular}{lrrrrrrr}\toprule
 & &\multicolumn{3}{c}{Maximum measured sign error}&\multicolumn{3}{c}{Missing IDs}\\
\cmidrule(lr){3-5}\cmidrule(lr){6-8}
Band $\delta$ & Levels & P & R1 & R3 & P & R1 & R3\\\midrule

$1/16$ & 4 & 0.4633 & 0.7595 & 0.8848 & 0 & 0 & 0 \\
$1/16$ & 8 & 0.0221 & 0.3604 & 0.2067 & 0 & 0 & 0 \\
$1/16$ & 12 & $2.09\times 10^{-6}$ & 0.3611 & 0.1140 & 0 & 0 & 0 \\
$1/256$ & 4 & 0.9490 & 0.9932 & 0.9983 & 0 & 0 & 0 \\
$1/256$ & 8 & 0.7129 & 0.9134 & 0.9728 & 0 & 0 & 0 \\
$1/256$ & 12 & 0.1532 & 0.7812 & 0.6935 & 0 & 0 & 0 \\
$1/4096$ & 4 & 0.9967 & 0.9999 & 1.0000 & 0 & 0 & 0 \\
$1/4096$ & 8 & 0.9781 & 0.9981 & 0.9997 & 0 & 0 & 0 \\
$1/4096$ & 12 & 0.8635 & 0.9757 & 0.9947 & 16 & 0 & 0 \\

\bottomrule\end{tabular}
\end{table}

The maximum-error target was \CkTarget{} on the measurement mesh. At the widest band R3 matched the cubic's lowest successful measured budget. At the middle band only the cubic met the target. At the narrowest band no tested circuit met it. All offline fits reached the \FitCap-iteration limit at fixed exponent $1/4$. With ideal real division, R3 at the narrowest band would replace \CkIdeal{} strict-cutoff IDs. Finite reciprocal evaluation changes the shape of the comparator, and ranking compares sums of its outputs. A small measured sign error, an accurate rational fit, and preservation of the returned set are distinct endpoints. The paired intervals are descriptive across seed groups without a multiplicity adjustment.

\FloatBarrier
\singlespacing

\begingroup\small
\pdfbookmark[1]{References}{refs}

\endgroup
\end{document}